\documentclass[11pt,a4paper]{article}
\usepackage[margin=24mm]{geometry}
\usepackage{amsmath,amssymb,graphicx,booktabs}
\usepackage[colorlinks=true,linkcolor=blue,citecolor=blue,urlcolor=blue]{hyperref}

\newcommand{\Htwo}{\mathrm{H}_2^+}
\title{Compact complex Gaussian representations of strong-field ionization in circular and bicircular laser fields}
\author{A. Jaron$^{1,2}$\\[2pt]
\small $^{1}$Nicolaus Copernicus University in Toru\'{n}, Toru\'{n}, Poland\\
\small $^{2}$SciComp QLab LLC}
\date{December 29, 2026}
\begin{document}
\maketitle
\begin{abstract}
We investigate complex Gaussian representations of ionization resonances of hydrogen and the fixed-nuclei molecular ion $\Htwo$ in circular and counter-rotating bicircular laser fields in the near- and mid-infrared regime. The rotating-frame transformation eliminates the time dependence for circular polarization and axial alignment, and reduces the $\omega$--$2\omega$ counter-rotating problem to harmonics of $3\omega$. Mixed real and complex Gaussian bases represent both the initially bound electronic state and the resonance associated with escape. For hydrogen, a fixed spatial basis of 266 functions with $\ell\leq 6$ reproduces finite-basis complex-rotated Laguerre reference rates to within one percent at the investigated wavelengths of 800--3200 nm. For the counter-rotating field, the same spatial basis gives sub-percent agreement with reference calculations from 1600 to 3200 nm when additional residual Floquet blocks are included. For $\Htwo$ at an internuclear separation of 2 a.u., a two-centre parity-adapted basis of 418 functions gives sub-percent agreement with independently discretized prolate-spheroidal reference rates at the investigated field strengths. The rate enhancement relative to static-field ionization decreases towards longer wavelengths; numerical results are consistent with a leading quadratic frequency correction near the static limit. These results establish a compact route to total resonance widths, without requiring the same representation to reproduce asymptotic photoelectron distributions, and motivate extensions to molecular electronic-structure methods.
\end{abstract}

\section{Introduction}

The direct description of ionization in a long-wavelength intense laser field presents a demanding numerical problem. The classical quiver radius increases with decreasing frequency as $F/\omega^2$, and the approximate minimum number of photons required to ionize behaves as $\lceil (I_p+U_p)/\omega\rceil$, where $I_p$ is the ionization potential and $U_p$ is the ponderomotive energy. For a circular field of vector amplitude $F$, $U_p=F^2/(2\omega^2)$. At fixed $F$ this photon-number estimate grows approximately as $\omega^{-3}$ in the low-frequency limit. Resolving the outgoing electron and its angular distribution can therefore require a large spatial and angular representation.

The total ionization rate, however, can be obtained from the imaginary part of a resonance quasienergy rather than by resolving the asymptotic distribution. Complex-coordinate and complex-basis-function techniques provide a natural approach to such resonances \cite{McCurdy1978,Shakeshaft1990,Plummer1995,Plummer1998}. A mixed real and complex Gaussian formulation of non-Hermitian Floquet theory was developed in earlier joint work by Jaron and Xia \cite{JaronXia,Xia2016}, including the construction and stabilization-based optimization of Gaussian basis functions. The present study is an independent extension of that framework, directed at a different physical and computational question: whether the total width of a long-wavelength resonance can be calculated using a compact fixed spatial Gaussian basis after exploiting rotational symmetry.

The use of complex Gaussian exponents for photoionization and continuum representations is well established \cite{Morita2008,Ammar2020,Ammar2021}. Complex Gaussian techniques have also made static-field molecular ionization accessible in coupled-cluster calculations \cite{Jagau2018}. The multicentre integral structure of Gaussians makes it possible, in principle, to incorporate a resonance representation into existing molecular electronic-structure machinery. Time-dependent Gaussian approaches provide a complementary route for finite-pulse problems \cite{Schrader2024}. Here we instead consider continuous periodic fields and calculate resonance widths directly.

The rotating-frame representation of circular strong-field dynamics and the approach to static ionization have a substantial history \cite{Shakeshaft1990,Potvliege1992,Mauger2014}. We do not claim a new rotating-frame transformation or a new general theory of the static-field limit. Our emphasis is the numerical compactness of atom-centred complex Gaussian resonance representations in this regime, including the two-centre molecular case and the extension to counter-rotating bicircular fields. For both hydrogen and $\Htwo$, we benchmark the Gaussian calculations against a separate radial or two-centre discretization and delimit the regimes in which the reported numerical agreement is obtained. All quantities are given in atomic units unless specified otherwise.

\section{Theory}
\subsection{Floquet resonances and rotating-frame symmetry}

For a Hamiltonian $H(t+T)=H(t)$, the Floquet state is
\begin{equation}
 \Psi(\mathbf r,t)=e^{-i\varepsilon t}\Phi(\mathbf r,t),\qquad
 \Phi(\mathbf r,t+T)=\Phi(\mathbf r,t),
\end{equation}
where
\begin{equation}
 \bigl(H(t)-i\partial_t\bigr)\Phi=\varepsilon\Phi,\quad
 \varepsilon=E_{\rm R}-\frac{i}{2}\Gamma.
\end{equation}
The width $\Gamma=-2\operatorname{Im}\varepsilon$ describes exponential decay of an isolated metastable Floquet state. In the convention $\Phi=\sum_n e^{-in\omega t}\phi_n$, the diagonal block is $H_0-n\omega$. A positive $n$ denotes net absorption.

We take the circular electric field to lie in the $xy$ plane and consider the length-gauge Hamiltonian
\begin{equation}
 H(t)=H_0+F_1(x\cos\omega t+y\sin\omega t),\quad H_0=\frac{\mathbf p^2}{2}+V.
\end{equation}
If $[H_0,L_z]=0$, the transformation
\begin{equation}
 U(t)=e^{-i\omega t L_z},\qquad \Psi(t)=U(t)\Psi_{\rm rot}(t)
\end{equation}
gives
\begin{equation}
 \boxed{H_{\rm rot}=H_0+F_1x-\omega L_z.}
 \label{eq:rot}
\end{equation}
Thus a single time-independent non-Hermitian eigenproblem replaces the Floquet channel ladder. Expanding in angular-momentum eigenstates about the $z$ axis ties the lab-frame Fourier index to the magnetic quantum number, $n=m$ in the ground-state sector. This reduction applies to atomic central potentials and to a linear molecule with its internuclear axis along $z$, but not to a general molecular orientation.

For a counter-rotating second harmonic,
\begin{equation}
 V_2(t)=F_2(x\cos 2\omega t-y\sin 2\omega t),
\end{equation}
the same transformation gives
\begin{equation}
 H_{\rm rot}(t)=H_{\rm rot}
 +F_2(x\cos3\omega t-y\sin3\omega t).
 \label{eq:birot}
\end{equation}
Writing the periodic rotating-frame state as
\begin{equation}
 \Phi_{\rm rot}(\mathbf r,t)=
 \sum_{k=-K}^{K}e^{-3ik\omega t}\phi_k(\mathbf r)
\end{equation}
leads to coupled blocks with diagonal operators $H_{\rm rot}-3k\omega$. The second field couples $k$ to $k\pm1$ and changes $m$ by one with the corresponding sign. In the lab frame the permitted indices satisfy $n=m+3k$. The factor of three reflects the combined spatial and temporal symmetry of the counter-rotating $\omega$--$2\omega$ drive.

\subsection{Mixed real and complex Gaussian representations}

Hydrogen radial basis functions for $u_{\ell m}=rR_{\ell m}$ are
\begin{equation}
 g_{\ell j}(r)=N_{\ell j}r^{\ell+1}\exp(-\alpha_{\ell j}r^2),
 \qquad \operatorname{Re}\alpha_{\ell j}>0.
\end{equation}
The compact real exponents describe the localized part of the resonance, while diffuse complex exponents provide an outgoing-wave-adapted representation. The distinction does not imply a sharp spatial partition of the resonance or an exact outgoing subspace. The Hamiltonian is evaluated without complex scaling in this mixed basis. We use the bilinear radial product $\int_0^\infty g_{\ell i}(r)g_{\ell j}(r)\,dr$, with no complex conjugation of the radial functions. The angular factors use the usual spherical-harmonic dual convention; the angular matrix element uses $Y_{\ell m}^{*}$ on the left. With a consistent angular phase convention, the resulting radial-block representations used here are complex symmetric. This is not the literal full-space c-product of two complex spherical harmonics.

For hydrogen the overlap and field-free Hamiltonian blocks, including the normalization factors, follow from elementary Gaussian integrals. If $p_{ij}=\alpha_i+\alpha_j$ and
\begin{equation}
 I_q(p)=\int_0^\infty r^q e^{-pr^2}\,dr
       =\tfrac12 p^{-(q+1)/2}\Gamma_{\rm E}\bigl((q+1)/2\bigr),
\end{equation}
where $\Gamma_{\rm E}$ denotes the Euler gamma function, then
\begin{align}
 S_{ij}^{(\ell)} &= N_i N_j I_{2\ell+2}(p_{ij}),\\
 H_{ij}^{(\ell)} &= N_i N_j\left[
 \frac{(2\ell+3)\alpha_i\alpha_j}{p_{ij}} I_{2\ell+2}(p_{ij})
 -I_{2\ell+1}(p_{ij})\right],\\
 D_{ij}^{(\ell,\ell+1)}&=N_iN_j I_{2\ell+4}(p_{ij}).
\end{align}
The dipole couplings follow by multiplying $D$ by angular couplings. The angular-momentum operator is diagonal in $m$. The resonance is found from the generalized eigenvalue problem
\begin{equation}
 \mathsf H\mathbf c=\varepsilon\mathsf S\mathbf c
 \label{eq:gen}
\end{equation}
using shift-invert iterations initialized by the field-free ground-state eigenvector in the central block. The computed width is a resonance eigenvalue diagnostic, not a population loss calculated with the bilinear product.

The complex exponents in the hydrogen calculations are
\begin{equation}
 \alpha_j=0.01\,(1.8)^j e^{-2i\theta},\quad j=0,\ldots,7,
 \label{eq:h-exps}
\end{equation}
for each partial wave. Here $\theta$ is the coordinate-rotation angle used to define the exponents. The compact real exponents for $\ell=0,1,2,3$ are geometric progressions $(a,b,N)=(0.07,1.9,17)$, $(0.1,2.4,6)$, $(0.12,2.6,3)$, and $(0.2,3,1)$, respectively, in the notation $a b^j$, $j=0,\ldots,N-1$. There are no additional real functions for $\ell\geq4$. The even reflection sector about the $xy$ plane contains $\ell+m$ even, with $\ell+1$ angular functions for a given $\ell$. Consequently, the dimension at $\ell_{\max}=6$ is $\sum_{\ell=0}^6(\ell+1)(8+N_{\ell})=266$. The complex exponents are fixed, not optimized separately at each wavelength.

For the bicircular problem the spatial dimension is still 266, while the full matrix dimension is $266(2K+1)$. The computational cost depends also on $K$, the diagonalization procedure, conditioning, and resonant structure. These results do not assert wavelength-independent cost for arbitrary fields.

\subsection{Two-centre molecular basis and reference calculations}

For $\Htwo$ we place the two nuclei a distance $R=2$ apart along the $z$ axis and use atom-centred solid-harmonic Gaussians, with radial factors $r_A^\ell e^{-\alpha r_A^2}$ about each nucleus $A$. The even $z\mapsto-z$ reflection sector is selected by taking the appropriate linear combination of the two equivalent centres for each $(\ell,m)$. The circular field perpendicular to the molecular axis preserves this symmetry. The $m$-resolved dipole couplings connect adjacent magnetic sectors.

The complex exponent sequence is $0.006(1.8)^j e^{-2i\theta}$, $j=0,\ldots,7$, with $\theta=20^\circ$. Real exponents for $\ell=0,\ldots,5$ use $(a,b,N)=(0.07,1.9,16)$, $(0.07,2.1,9)$, $(0.1,2.3,6)$, $(0.15,2.5,4)$, $(0.25,2.5,2)$, and $(0.35,1,1)$. At $\ell_{\max}=5$, there are 418 symmetry-adapted spatial functions. We evaluate the molecular Gaussian matrix elements by numerical quadrature in prolate-spheroidal coordinates; the availability of analytic multicentre Gaussian integral methods is a motivation for subsequent integration with molecular electronic-structure codes, rather than a claim about the present quadrature implementation.

For comparison, hydrogen reference rates are computed in a uniformly complex-rotated radial Laguerre representation. The circular reference uses 36 radial functions per partial wave, $\ell_{\max}=14$, and reference rotation angle $0.5$ radians. The bicircular reference uses 20 radial functions per partial wave, $\ell_{\max}=8$, the same rotation angle and $K=8$. In molecular calculations the reference is a separate prolate-spheroidal basis with rotated $\xi-1$ and associated Legendre functions in $\eta$; the reference parameters are 28 radial functions, angular cutoff 16, magnetic cutoff $|m|\leq12$, radial scale $\beta=2$, and rotation angle $0.4$ radians. The field-free molecular reference energy is $-1.10263421$ (electronic energy; the constant $1/R$ is omitted). Throughout, reference means these finite high-resolution numerical representations, not an exact solution or a rigorous numerical error bound. At selected endpoints, enlarging and changing the references gives the following stability checks. For hydrogen in a circular field of $F_1=0.0534$, increasing to 40 radial functions and $\ell_{\max}=16$ with angle $0.45$ radians changes the rate by $0.00033\%$ at 800 nm and less than $10^{-5}\%$ at 3200 nm. For the bicircular field, changing to 22 radial functions, $\ell_{\max}=9$ and $K=10$ changes the reference rate by $0.0373\%$ at 1600 nm and $0.00082\%$ at 3200 nm. For $\Htwo$ at $F_1=0.12$, changing the reference to 30 radial functions, angular cutoff 18, $|m|\leq14$, $\beta=2.2$ and angle $0.45$ radians changes the results by less than $0.003\%$ at 800 and 3200 nm. These tests are representative numerical stability checks within the respective reference formulations.

\section{Hydrogen: circular polarization}

\begin{figure}[!htbp]
 \centering
 \includegraphics[width=\linewidth]{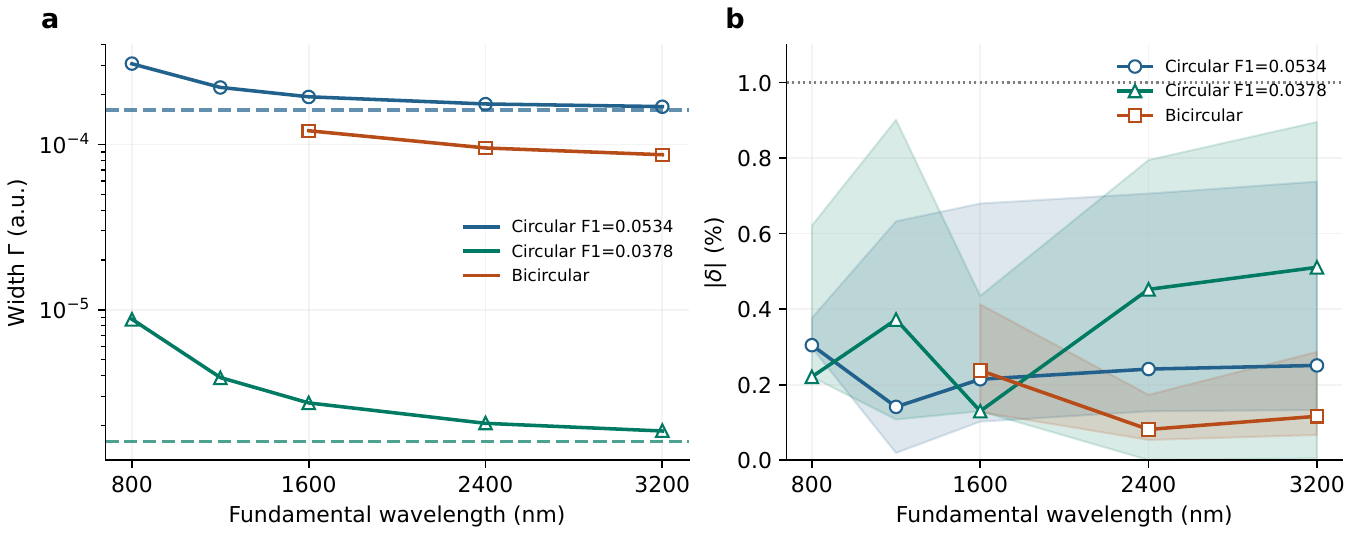}
 \caption{Hydrogen ionization widths in the circular (two field amplitudes) and counter-rotating bicircular fields. Solid curves connect finite-basis reference calculations; open markers denote the 266-function Gaussian spatial representation at $\theta=18^\circ$. Dashed lines are the corresponding circular-field static widths. The bicircular reference is evaluated only at 1600, 2400 and 3200 nm. The right panel shows absolute relative Gaussian-reference differences at $18^\circ$ with bands spanning the three sampled angles.}
 \label{fig:h}
\end{figure}

The magnitude of a circular electric field is constant; hence its cycle-averaged intensity is $I=2(3.50945\times10^{16})F_1^2~\mathrm{W/cm^2}$. We consider $F_1=0.0534$ and $0.0378$ a.u. (approximately $2.0\times10^{14}$ and $1.0\times10^{14}~\mathrm{W/cm^2}$). The reference calculations at $\omega=0$ provide static widths for the same field amplitude. Table~\ref{tab:hcir} compares the Gaussian and Laguerre widths at representative wavelengths. At the nominal angle $18^\circ$, the differences across both amplitudes and the five finite wavelengths do not exceed $0.52\%$; over the three sampled angles the maximum difference at finite wavelength is $0.91\%$. Figure~\ref{fig:h} displays the wavelength dependence, including the rotation-angle variation at fixed Gaussian basis size.

\begin{table}[!htbp]
\centering
\caption{Circular-field hydrogen widths (a.u.). Gaussian width is shown at $\theta=18^\circ$; $\delta$ is its signed relative difference and $\max|\delta|$ is taken over $\theta=14^\circ,18^\circ,22^\circ$.}\label{tab:hcir}
\begin{tabular}{rrcccc}
\toprule
$F_1$ & $\lambda$ (nm) & Reference & Gaussian & $\delta$ (\%) & $\max|\delta|$ (\%) \\
\midrule
0.0534 & 800 & $3.0695\times10^{-4}$ & $3.0788\times10^{-4}$ & +0.305 & 0.376 \\
0.0534 & 1600 & $1.9391\times10^{-4}$ & $1.9349\times10^{-4}$ & -0.214 & 0.680 \\
0.0534 & 3200 & $1.6921\times10^{-4}$ & $1.6878\times10^{-4}$ & -0.251 & 0.737 \\
0.0534 & Static & $1.6130\times10^{-4}$ & $1.6087\times10^{-4}$ & -0.267 & 0.810 \\
0.0378 & 800 & $8.7690\times10^{-6}$ & $8.7497\times10^{-6}$ & -0.221 & 0.621 \\
0.0378 & 1600 & $2.7334\times10^{-6}$ & $2.7370\times10^{-6}$ & +0.130 & 0.435 \\
0.0378 & 3200 & $1.8490\times10^{-6}$ & $1.8584\times10^{-6}$ & +0.511 & 0.895 \\
0.0378 & Static & $1.6010\times10^{-6}$ & $1.6093\times10^{-6}$ & +0.519 & 1.000 \\
\bottomrule
\end{tabular}
\end{table}

\begin{figure}[!htbp]
 \centering
 \includegraphics[width=0.72\linewidth]{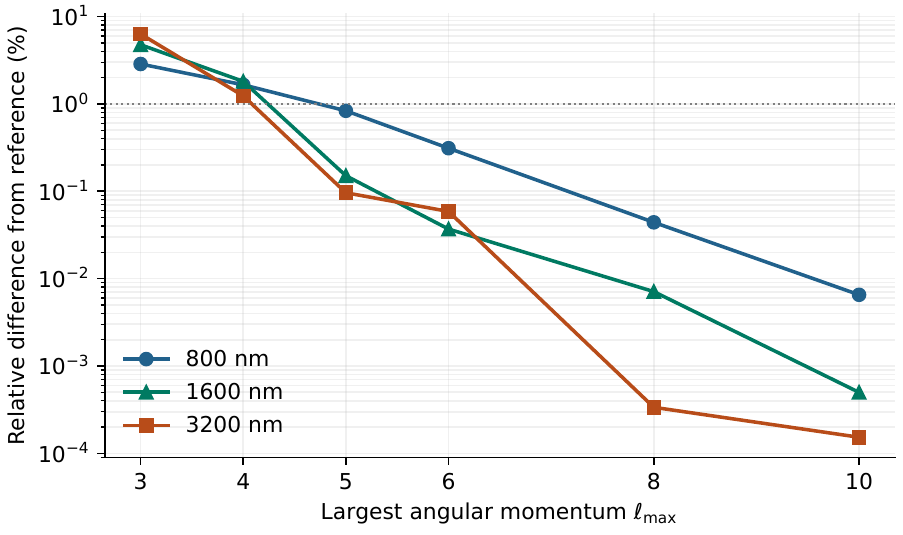}
 \caption{Angular-cutoff dependence of the circular-field Laguerre reference for $F_1=0.0534$. The plotted quantity is the absolute relative difference from its value at $\ell_{\max}=14$, for 36 radial functions per partial wave. This finite-reference convergence test is distinct from the Gaussian discretization difference in Fig.~\ref{fig:h}.}
 \label{fig:angular}
\end{figure}

For $F_1=0.0534$, an approximate photon-energy threshold in the lab frame, $N_{\min}=\lceil(I_p+U_p)/\omega\rceil$ with $I_p=0.5$, increases from 17 at 800 nm to 80 at 1600 nm and 530 at 3200 nm. This is a channel-count estimate ignoring bound-state Stark shifts; it is not an inferred photon-resolved spectrum. Nevertheless, the rate in Table~\ref{tab:hcir} is accurately reproduced by a fixed small spatial angular cutoff. Figure~\ref{fig:angular} shows the change in the Laguerre reference width as the angular cutoff is varied with its radial basis fixed. This is evidence for convergence of a total width within the rotating-frame length-gauge representation, not evidence that the truncated basis resolves the asymptotic angular momentum of a photoelectron.

Physically, the total rate can be sensitive to the resonance in the interaction and escape region rather than to the full continuum wavefunction in the far field. However, the finite angular projection of the length-gauge field also modifies the far-field channel structure. In particular, convergence of a finite angular representation cannot by itself establish the accuracy of high-order asymptotic magnetic channels. The present results should therefore be interpreted as convergence tests for the total resonance width against independent numerical representations. Additional high-resolution propagation or outgoing-boundary benchmarks, particularly at the longest wavelengths, would be valuable for establishing the absolute accuracy of the rates.

\section{Hydrogen: counter-rotating bicircular fields}

We take $F_1=0.0378$ at the fundamental and $F_2=0.0189$ at the counter-rotating second harmonic. The cycle-averaged intensity is proportional to $F_1^2+F_2^2$, giving approximately $1.25\times10^{14}~\mathrm{W/cm^2}$. The instantaneous magnitude of the field varies over a cycle; consequently, its quasi-static comparison would be to a cycle average of the static rates, rather than a static rate at one amplitude. The principal comparison here is instead with the two-colour Floquet reference defined above.

\begin{table}[!htbp]
\centering
\caption{Counter-rotating bicircular hydrogen widths (a.u.), $F_1=0.0378$ and $F_2=0.0189$. Both reference and Gaussian width use $K=8$; $\delta$ and $\max|\delta|$ as in Table~\ref{tab:hcir}. $\Delta_6=100(\Gamma_{K=6}/\Gamma_{K=8}-1)$ at $\theta=18^\circ$ is a residual Floquet cutoff test.}\label{tab:hbic}
\begin{tabular}{rccccc}
\toprule
$\lambda$ (nm) & Reference & Gaussian & $\delta$ (\%) & $\max|\delta|$ (\%) & $\Delta_6$ (\%) \\
\midrule
1600 & $1.2088\times10^{-4}$ & $1.2059\times10^{-4}$ & -0.238 & 0.413 & -0.192 \\
2400 & $9.5124\times10^{-5}$ & $9.5047\times10^{-5}$ & -0.081 & 0.173 & +0.018 \\
3200 & $8.6554\times10^{-5}$ & $8.6453\times10^{-5}$ & -0.116 & 0.287 & -0.000 \\
\bottomrule
\end{tabular}
\end{table}

Table~\ref{tab:hbic} gives the reference and Gaussian rates, with maximum relative difference $0.42\%$ over the three angles and wavelengths. The additional index $K$ controls convergence independently of the spatial angular cutoff. At 3200 nm the difference between $K=6$ and $K=8$ is very small, whereas at shorter wavelengths it is larger. The 266 functions characterize the spatial discretization only; at $K=8$ the full dimension is 4522. At 800 and 1200 nm the wider angular convergence was not sufficiently stable to quote sub-percent rates in the exploratory calculations; these wavelengths are excluded from the bicircular quantitative claim. Strong-field excitation of Rydberg states by counter-rotating fields has been reported in calculations \cite{Venzke2020}; resonant structure may be relevant to the short-wavelength convergence difficulty, but this mechanism is not demonstrated here.

\section{Molecular ion: circular polarization}

\begin{figure}[!htbp]
 \centering
 \includegraphics[width=\linewidth]{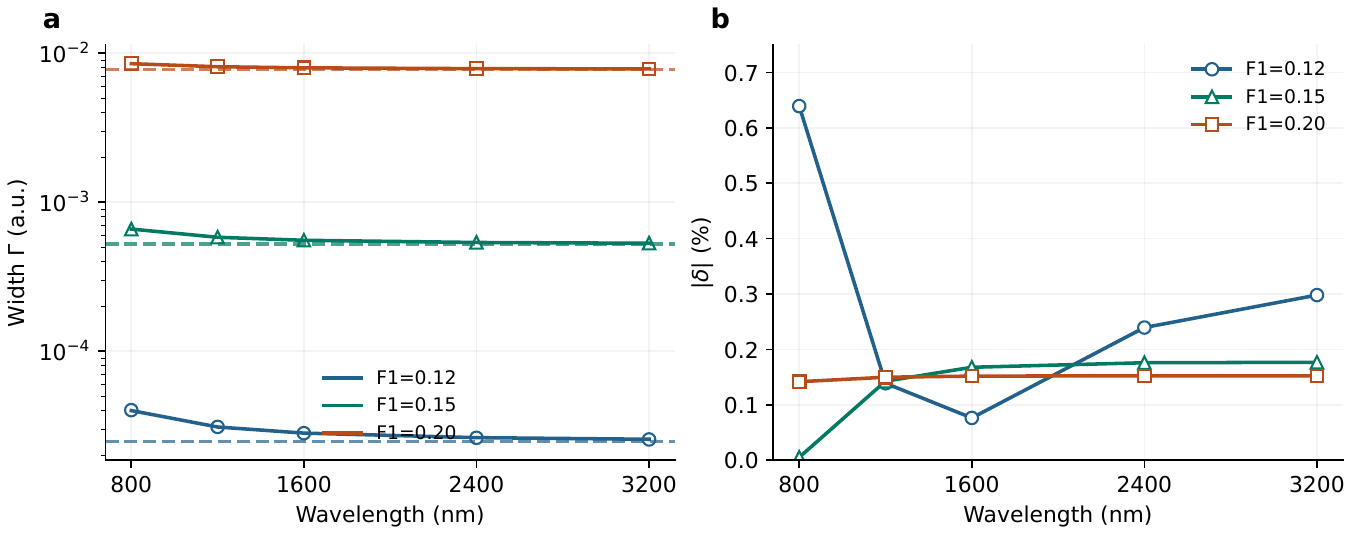}
 \caption{Circular-field widths of $\Htwo$ for $R=2$ and the molecular axis parallel to the propagation direction. Solid curves connect reference calculations; open markers are results of the 418-function two-centre Gaussian basis. Dashed lines give corresponding static-field widths. The right panel displays absolute relative Gaussian-reference differences.}
 \label{fig:h2}
\end{figure}

We now consider $\Htwo$ at fixed internuclear separation $R=2$ with the molecular axis along the propagation direction. This geometry retains the exact reduction in Eq.~\eqref{eq:rot}. It provides a molecular test beyond a single atomic centre, while avoiding additional orientation-dependent Fourier blocks. Table~\ref{tab:h2} and Fig.~\ref{fig:h2} compare two-centre Gaussian rates with independently discretized prolate-spheroidal results for three field amplitudes. Both finite representations approach their static-field results at longer wavelength. The spatial basis is unchanged for the indicated wavelengths; the maximum relative difference at any investigated field and finite wavelength is $0.64\%$.

\begin{table}[!htbp]
\centering
\caption{Circular-field $\Htwo$ widths (a.u.) at $R=2$. The Gaussian basis contains 418 symmetry-adapted functions at $\theta=20^\circ$. $\delta$ denotes the signed relative Gaussian-reference difference.}\label{tab:h2}
\begin{tabular}{rrccc}
\toprule
$F_1$ & $\lambda$ (nm) & Reference & Gaussian & $\delta$ (\%) \\
\midrule
0.12 & 800 & $4.0029\times10^{-5}$ & $4.0285\times10^{-5}$ & +0.639 \\
0.12 & 1600 & $2.8247\times10^{-5}$ & $2.8226\times10^{-5}$ & -0.076 \\
0.12 & 3200 & $2.5694\times10^{-5}$ & $2.5617\times10^{-5}$ & -0.298 \\
0.12 & Static & $2.4876\times10^{-5}$ & $2.4782\times10^{-5}$ & -0.374 \\
0.15 & 800 & $6.6144\times10^{-4}$ & $6.6140\times10^{-4}$ & -0.005 \\
0.15 & 1600 & $5.5621\times10^{-4}$ & $5.5715\times10^{-4}$ & +0.168 \\
0.15 & 3200 & $5.3130\times10^{-4}$ & $5.3224\times10^{-4}$ & +0.177 \\
0.15 & Static & $5.2312\times10^{-4}$ & $5.2404\times10^{-4}$ & +0.176 \\
0.20 & 800 & $8.5225\times10^{-3}$ & $8.5346\times10^{-3}$ & +0.142 \\
0.20 & 1600 & $7.9907\times10^{-3}$ & $8.0028\times10^{-3}$ & +0.152 \\
0.20 & 3200 & $7.8587\times10^{-3}$ & $7.8707\times10^{-3}$ & +0.152 \\
0.20 & Static & $7.8148\times10^{-3}$ & $7.8267\times10^{-3}$ & +0.152 \\
\bottomrule
\end{tabular}
\end{table}

These results demonstrate the utility of a compact, symmetry-adapted two-centre representation for this specific one-electron molecular problem. The numerical agreement is not a general statement about arbitrarily oriented molecules, very weak-field widths, or many-electron systems. The treatment of other orientations would require retaining explicit time-dependent couplings, and the resolving power needed for partial ionization channels may be substantially higher.

\section{Approach to the static limit}

An important physical feature of the circular-field calculations is that the excess width relative to the static field decreases as the wavelength increases. For the weaker hydrogen field, the enhancement at 800 nm is substantially larger than at the stronger field, while both approach the static result at long wavelength. The molecular results display a similar approach to the static limit. This is consistent with the known low-frequency theory of strong-field ionization \cite{Shakeshaft1990,Potvliege1992,Mauger2014}.

The symmetry of Eq.~\eqref{eq:rot} provides a useful way to examine the leading frequency dependence. Reflection in the $xz$ plane preserves $H_0+F_1x$ and changes the sign of $L_z$, so that $H_{\rm rot}(\omega)$ and $H_{\rm rot}(-\omega)$ are symmetry-related. For a resonance branch connected smoothly to a nondegenerate static resonance, an even expansion is natural,
\begin{equation}
 \varepsilon(\omega)=\varepsilon_{\rm dc}+C_2\omega^2+O(\omega^4).
 \label{eq:lowfreq}
\end{equation}
The statement is conditional on the existence of the expansion for the tracked resonance; it is not a proof of analyticity through thresholds or degeneracies. In a finite non-Hermitian representation with normalized left and right eigenvectors,
\begin{equation}
 C_2=\langle \widetilde\psi_0|L_z Q
 (\varepsilon_{\rm dc}-H_{\rm dc})^{-1}_{Q}
 Q L_z|\psi_0\rangle,
 \label{eq:resolvent}
\end{equation}
where $H_{\rm dc}=H_0+F_1x$, $\langle\widetilde\psi_0|\psi_0\rangle=1$, and $Q=1-|\psi_0\rangle\langle\widetilde\psi_0|$ is the complementary projector. The inverse is the reduced resolvent on the complementary subspace. The first-order term $\langle\widetilde\psi_0|L_z|\psi_0\rangle$ vanishes by the same reflection symmetry. Equation~\eqref{eq:resolvent} is the standard second-order perturbation expression for the isolated resonance; it is included to connect the representation with a physical low-frequency diagnostic, not claimed as a new low-frequency theory. In particular,
\begin{equation}
 \Gamma(\omega)-\Gamma_{\rm dc}
 =-2\operatorname{Im}(C_2)\omega^2+O(\omega^4).
\end{equation}

\begin{figure}[!htbp]
 \centering
 \includegraphics[width=\linewidth]{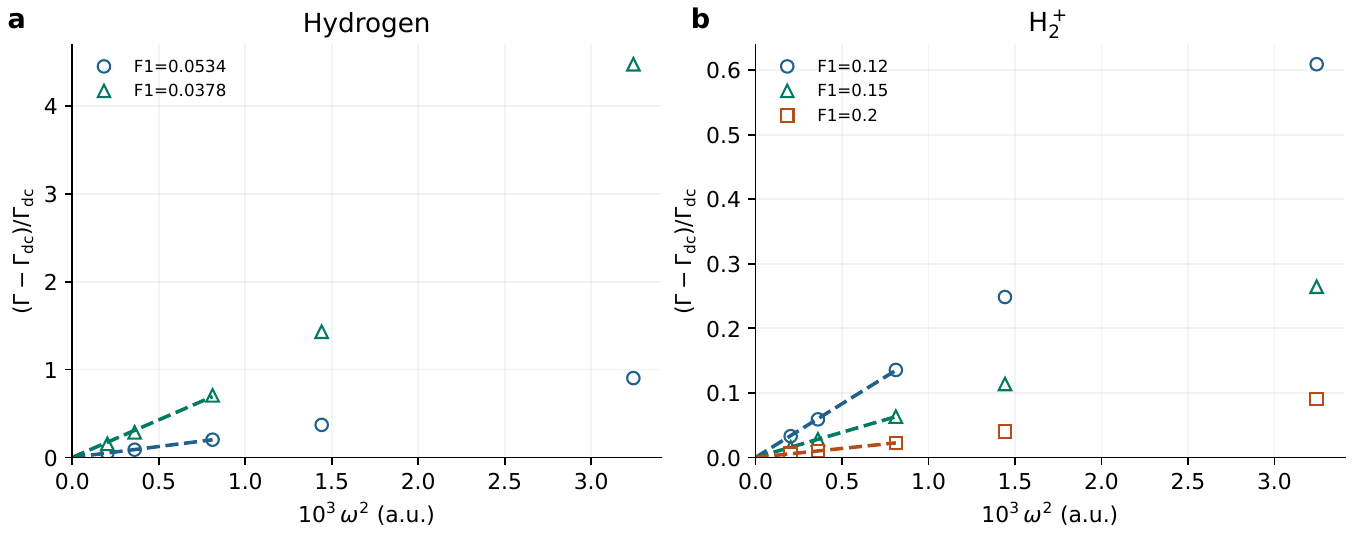}
 \caption{Fractional excess circular-field width relative to the finite-reference static width, plotted against $\omega^2$. Symbols are the computed finite-frequency reference results. Dashed lines are zero-intercept least-squares guides to the three longest-wavelength points for each field amplitude. This tests the leading quadratic trend, rather than establishing exact frequency asymptotics.}
 \label{fig:static}
\end{figure}

Figure~\ref{fig:static} tests the quadratic frequency dependence by plotting $(\Gamma(\omega)-\Gamma_{\rm dc})/\Gamma_{\rm dc}$ versus $\omega^2$ for the atomic and molecular calculations. The guiding lines are fitted only to the 1600, 2400 and 3200 nm points, with the intercept fixed by the separately computed static result. The fitted fractional coefficients $(\Gamma-\Gamma_{\rm dc})/(\Gamma_{\rm dc}\omega^2)$ are approximately $248$ and $854$ a.u. for hydrogen at $F_1=0.0534$ and $0.0378$, respectively, and $166$, $78$, and $28$ a.u. for $\Htwo$ at $F_1=0.12$, 0.15, and 0.20, respectively. These are effective finite-frequency fits, not directly computed asymptotic coefficients. Deviations at larger frequencies are expected when higher orders in Eq.~\eqref{eq:lowfreq} become significant. This provides a compact physical interpretation of the wavelength dependence, and suggests a systematic calculation of the nonadiabatic coefficient in multicentre electronic-structure methods. The latter is not evaluated directly from Eq.~\eqref{eq:resolvent} in this work.

\section{Discussion and conclusions}

The principal finding is numerical: over the tested near- and mid-infrared ranges, fixed atom-centred complex Gaussian spatial bases give sub-percent agreement with finite-basis Laguerre and prolate-spheroidal reference resonance rates, for the circular and selected counter-rotating bicircular fields. The rotating-frame symmetry reduction is central to this compact representation. For circular polarization with axial alignment, the generalized eigenproblem has no remaining Floquet index. For bicircular fields, a modest but explicitly retained residual Floquet expansion is required. The approach is not a method for recovering the full far-field wavefunction or angularly resolved photoelectron spectrum, and it does not establish a wavelength-independent cost theorem.

The present calculations use one-electron systems. The analytic integral structure available for complex Gaussian orbitals provides a route towards a molecular many-electron implementation. In a real Cartesian Gaussian basis the $L_z$ contribution need not preserve complex symmetry, so general left and right eigenvectors and the appropriate non-Hermitian metric must be used. Extension to correlated many-electron resonance calculations, arbitrary molecular orientation, and independently validated far-field ionization remains future work. The molecular tests presented here demonstrate the utility of a multicentre Gaussian representation rather than an implementation of a general molecular coupled-cluster or density-functional scheme.

\section*{Acknowledgments}
This research was funded by the Polish National Agency for Academic Exchange (NAWA) under the Polish Returns (Polskie Powroty) programme. The author thanks Nicolaus Copernicus University in Toru\'{n} for its hospitality.

\section*{Data availability}
The data and programs that support the findings of this study are available from the author upon reasonable request. The original joint stabilization-based approach is attributed to Ref.~\cite{JaronXia} and the earlier dissertation \cite{Xia2016}.

\end{document}